\documentclass[conference]{IEEEtran}
\IEEEoverridecommandlockouts

\usepackage{cite}
\usepackage{amsmath,amssymb,amsfonts}
\usepackage{algorithmic}
\usepackage{graphicx}
\usepackage{textcomp}
\usepackage{xcolor}
\usepackage{booktabs}
\usepackage{url}
\usepackage{comment}
\usepackage{soul}
\usepackage{multirow}
\def\BibTeX{{\rm B\kern-.05em{\sc i\kern-.025em b}\kern-.08em
    T\kern-.1667em\lower.7ex\hbox{E}\kern-.125emX}}
\begin{document}

\title{
PromptDub: Multimodal Director Prompts for Expressive Dubbing Resynthesis
}


\author{\IEEEauthorblockN{Waris Quamer}
\IEEEauthorblockA{\textit{dept. of Computer Science and Engineering} \\
\textit{Texas A\&M University}\\
College Station, United States \\
quamer.waris@tamu.edu}
\and
\IEEEauthorblockN{Fanjie Kong}
\IEEEauthorblockA{
\textit{Amazon}\\
Seattle, United States \\
fanjikon@amazon.com}
}

\maketitle

\begin{abstract}
Expressive dubbing resynthesis requires speech that mirrors the emotional arc and delivery style of the original performance. Many expressive TTS systems use static emotion labels, text-only prompts, or utterance-level style cues that overlook the visual and acoustic context human dubbing artists naturally use. We introduce PromptDub, a multimodal dubbing-director pipeline that converts video, audio, and script into concise, human editable natural language directions for an LLM based TTS model. A vision language model captures scene dynamics and character affect; an audio language model extracts vocal delivery cues; and an LLM fuses both into structured director prompts encoding global affect and within-utterance emotional progression. We also introduce a DTW-based emotion trajectory metric for evaluating frame-level temporal emotional coherence in synthesized speech. On the MELD-ST benchmark, PromptDub improves global emotion similarity to 0.90 (vs. 0.87), reduces emotion-trajectory DTW distance by up to 54\%, and is preferred in 91\% of human ABX judgments for emotion and prosody alignment over strong expressive TTS baselines, without introducing a new acoustic or vocoder backbone.
\end{abstract}


\section{Introduction}
\label{sec:intro}
Human speech conveys more than just words. It carries emotion, intent, interpersonal stance, and scene dependent context that unfold over time and shape listener perception. Expressive text-to-speech (TTS) aims to synthesize speech that reflects not only the target words, but also speaking style, affect, and prosodic nuance. Such a capability is important for audiobooks, conversational agents, voice assistants, and media production. The demands are especially high in cinematic dubbing, where convincing speech must do more than read a script: it must reproduce the source actor's evolving performance, including timing, emphasis, emotional progression, and situational tone, while rendering that performance in a desired target voice.

Early expressive TTS systems controlled style through discrete emotion labels (\textit{e.g.}, happy, sad)~\cite{diatlova2023emospeech,guo2023emodiff,kang2023zet,tang2023emomix} or learned style embeddings~\cite{li2023styletts,zhang2025vevo}. Fine-grained emotion and intensity control has also been studied through controllable emotion embeddings and structured affect representations, such as iEmoTTS~\cite{zhang2023iemotts} and EmoSphere-TTS~\cite{cho2024emosphere}.
Other work has explored time-varying emotional control through explicit arousal/valence trajectories~\cite{wu2024laugh}.
More recent prompt-driven systems condition on free-form natural-language descriptions. PromptTTS~\cite{guo2023prompttts} and ParlerTTS~\cite{lyth2024natural} are such examples, which control attributes such as pitch, speaking rate, and intensity from text descriptions. EmoVoice~\cite{yang2025emovoice} enables fine-grained emotional control through natural-language prompts such as ``spoken with weary defeat.'' These systems make expressive control more flexible and interpretable than categorical labels or latent style codes, but they are typically driven by text-only descriptions or utterance-level controls, rather than by the audio-visual evidence available in a performed source clip.

In parallel, automated dubbing has received increasing attention as a multimodal speech generation problem. Recent systems model facial motion, visual context, or multimodal prosody to improve synchronization and expressiveness in video dubbing~\cite{zhao2025towards,zhao2024mcdubber,sung2025voicecraft,wang2025syncvoice,zheng2025deepdubber}, and cross-lingual prosody-transfer methods seek to preserve expressive delivery across languages~\cite{swiatkowski23_interspeech}. However, much of this work emphasizes speech-video alignment, lip synchronization, or learned prosody transfer. In contrast, our focus is the complementary problem of \emph{expressive dubbing resynthesis}: given a source clip with video, source audio, and a target script, the goal is to recover the source performance's emotional intent and vocal delivery, express them as a natural-language ``director note,'' and use that note to guide synthesis in a target speaker voice. This formulation isolates performance interpretation and expressive resynthesis from downstream language translation and lip-sync alignment, while retaining the multimodal cues that make dubbing expressive.

\begin{figure*}[!h]
    \centering
    \includegraphics[trim={30pt 30pt 10pt 20pt},clip,scale=0.29]{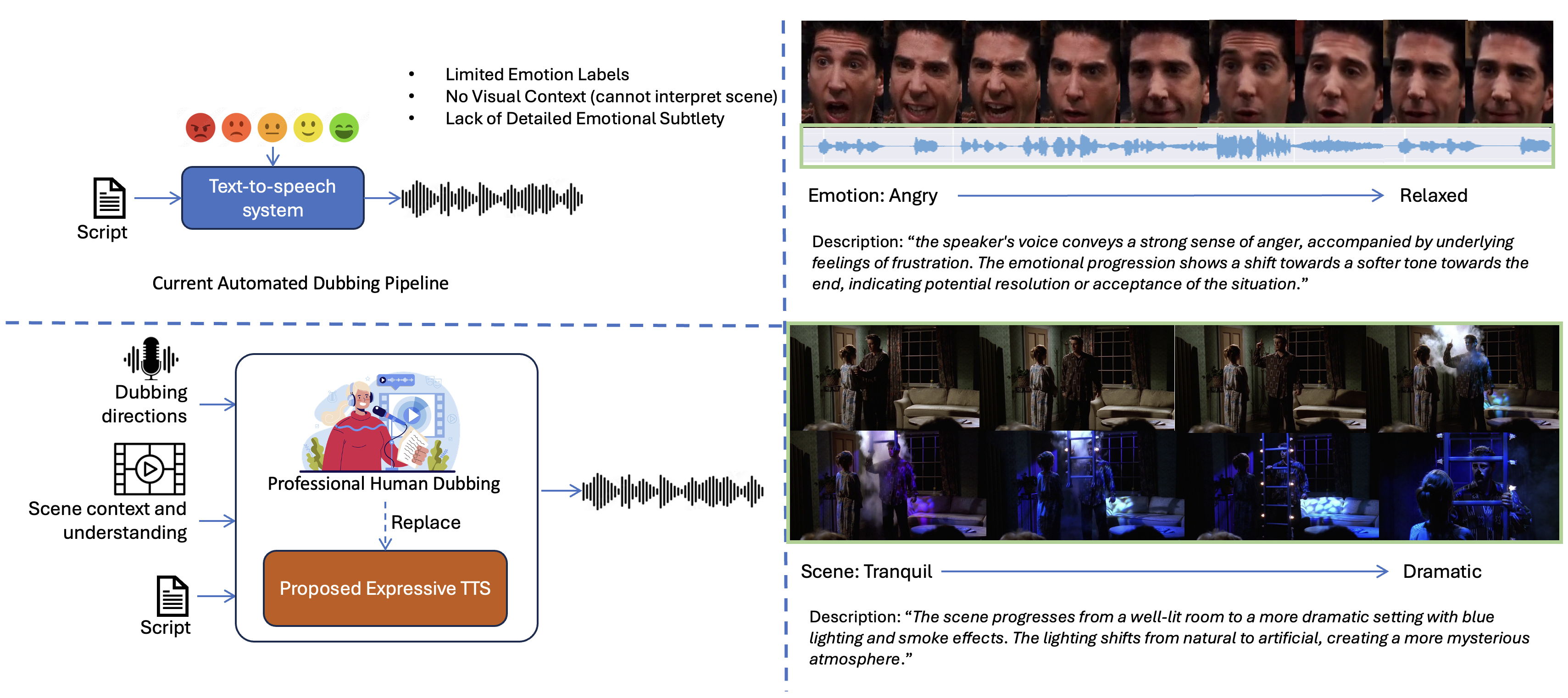}
    \vspace{-10pt}
    \caption{
    Motivation for multimodal director prompts. \textbf{Top-left:} conventional TTS-based dubbing typically conditions on the script and coarse emotion labels, missing scene context, vocal delivery, and fine-grained emotional progression. \textbf{Bottom-left:} PromptDub mirrors the human dubbing workflow by combining script, multimodal context, and dubbing directions to produce expressive synthesis. \textbf{Right:} examples of how audio and visual context support the construction of director-style instructions, capturing both vocal-emotional evolution and scene-level changes that are difficult to infer from text alone.
    }
    \label{fig:intro_diagram}
    \vspace{-15pt}
\end{figure*}

Despite recent progress, three gaps remain.

\noindent\textbf{(G1) Limited multimodal grounding.}
Most expressive TTS systems condition primarily on text or manually written style prompts, overlooking the visual and acoustic context that human dubbing actors naturally use, such as facial expression, body language, scene dynamics, vocal delivery, and the acoustic evidence of the source performance.

\noindent\textbf{(G2) Weak support for temporally evolving emotion.}
Expressive control is often provided as a single emotion label, a global prompt, or a coarse style embedding, making it difficult to capture within-utterance emotional change. Recent time-varying approaches~\cite{wu2024laugh} demonstrate the importance of temporal control, but typically represent emotion through low-level continuous trajectories rather than through interpretable language that can be inspected and edited.

\noindent\textbf{(G3) Limited interpretability and transferability of expressive control.}
Even when expressive control is available, it is often encoded in latent representations, model-specific conditioning signals, or prompts that are not grounded in the source performance. This makes it difficult to understand why a generated line sounds a certain way, to revise the intended performance manually, or to reuse the same expressive direction across different prompt-conditioned TTS systems.

These gaps are especially costly in dubbing, where success depends on more than intelligibility, naturalness, or speaker similarity. A dubbed line must reflect who is speaking, under what circumstances, with what emotional stakes, and how the character's state changes over the utterance. In contrast, human dubbing workflows address this through direction to performers where they are guided not only by the script, but also by scene context, character motivation, and vocal-performance cues. Our central premise is that an expressive synthesis system should be conditioned in the same way, not only by text, but by a concise, multimodal, human-readable description of the intended performance.

We propose \textbf{PromptDub}\footnote{Demo: \url{https://anonymousis23.github.io/demos/promptdub/}}, a multimodal \emph{dubbing-director} pipeline for expressive dubbing resynthesis. As illustrated in Figure~\ref{fig:intro_diagram}, PromptDub converts video, source audio, and script information into an editable natural-language direction, then uses this direction to condition an LLM-based expressive TTS model. 
Our contributions are:
\begin{itemize}
    \item We formulate expressive dubbing resynthesis as a multimodal \emph{director prompt generation} problem, distinguishing it from both standard expressive TTS and lip-sync oriented dubbing.

    \item We introduce PromptDub, a pipeline that converts visual context, source-side vocal delivery, and textual content into concise, human-editable director prompts for expressive speech synthesis.

    \item We validate the formulation through trajectory-level emotion evaluation, including a DTW-based emotion trajectory metric, component ablations, and cross-system prompt transfer experiments showing that the generated directions improve prompt-conditioned TTS systems beyond our own backbone.
\end{itemize}


\section{Method}
\label{sec:method}

\textbf{Task formulation.}
Given a source clip with video frames~$V$, original audio~$A_{\text{src}}$, and a target script~$T$ (the original transcript or its translation in another language), synthesize speech~$\hat{A}$ that (i)~speaks the target text, (ii)~preserves the time-varying emotional trajectory and delivery style of the source performance, and (iii)~renders the line in a specified target-speaker voice. This task differs from standard expressive TTS, where the input is usually text plus a manually specified style condition, because here the expressive control signal must be inferred from a performed audiovisual source clip. It also differs from lip-sync oriented dubbing systems~\cite{sung2025voicecraft,wang2025syncvoice} as our focus is emotional and prosodic fidelity rather than visual mouth synchronization.

In this paper, we evaluate primarily in a \emph{reconstruction setting}, where the target script is the ground-truth transcript and the system resynthesizes speech using the source clip's own multimodal cues. This isolates the quality of multimodal description extraction and expressive synthesis from downstream translation errors. The same formulation also supports translated scripts, but translation quality and lip-sync timing are outside the scope of this work.

\begin{figure}[!t]
    \centering
    \includegraphics[width=0.9\linewidth]{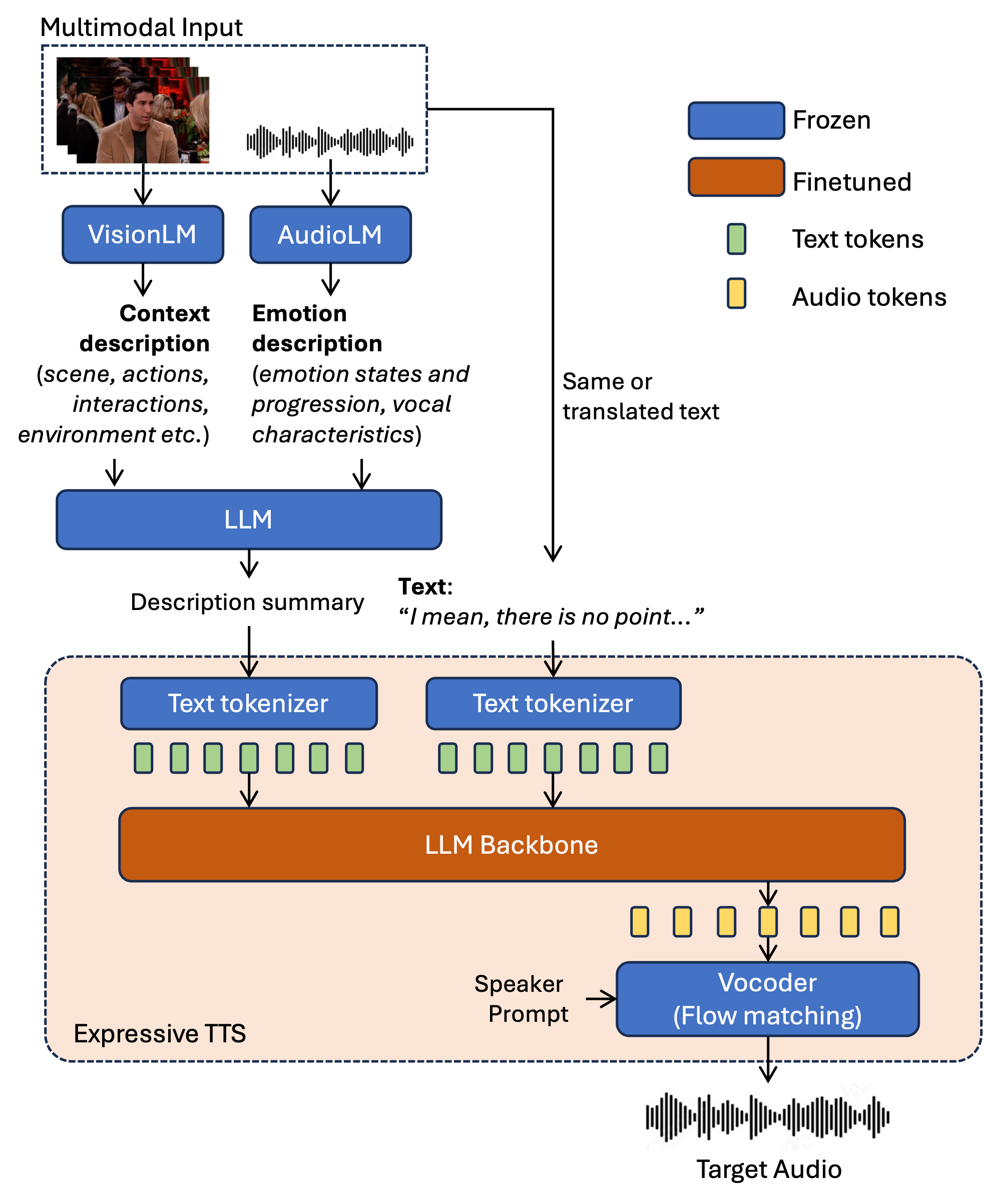}
    \vspace{-15pt}
    \caption{
    PromptDub overview. Stage~(a): VisionLM and AudioLM analyze the source clip, extracting scene context and source-side vocal delivery; fusion LLM compresses these outputs into concise director-style dubbing direction ($\leq$45 words). Stage~(b): the direction and target text condition an LLM-based token generator, while a neutral target-speaker reference is used only at the vocoder stage to provide timbre. This separates expressive control, provided by the director prompt, from speaker identity, provided by the neutral reference.
    }
    \label{fig:arch_diagram}
    \vspace{-15pt}
\end{figure}

Figure~\ref{fig:arch_diagram} illustrates the two-stage pipeline: (a)~multimodal description extraction and (b)~expressive speech synthesis, which are detailed below.

\subsection{Multimodal Description Extraction}

Our goal is to convert the source clip into a concise, human-readable dubbing direction that captures what a human director might tell a voice actor, including the scene situation, the speaker's apparent emotional state, how the emotion changes over the utterance, and the relevant vocal delivery cues. To do so, we use VisionLM and AudioLM to extract complementary information.

VisionLM extracts visual context, including scene setting (location, atmosphere, lighting), character relationships, visible emotional cues from facial expression and body language, and shot composition. AudioLM analyzes the source audio for emotional and vocal characteristics: primary and secondary emotional states, emotional progression (\textit{e.g.}, ``anxiety gives way to cautious hope''), vocal indicators such as pitch, speaking rate, tremor, and intensity, and the acoustic environment. These two branches are complementary: the visual stream explains the dramatic situation, while the audio stream captures how the source actor realizes that situation vocally. We use Video-Llama3-7B~\cite{zhang2025videollama} as VisionLM and Qwen2-Audio-7B-Instruct~\cite{Qwen2-Audio} as AudioLM.

Because the raw outputs from both models are verbose, partially redundant, and not directly suitable as TTS prompts, we fuse them with an LLM (Claude-3.7 Sonnet) using a fixed instruction template. The fusion prompt is designed to (i)~merge visual and acoustic evidence, (ii)~retain only cues relevant to dubbing performance, (iii)~avoid unsupported details, and (iv)~emit a structured director prompt under a strict $\leq$45-word budget. The word budget standardizes prompt length across samples, reduces irrelevant detail, and makes the resulting control signal easier to inspect and edit. No manual rewriting is performed during evaluation. An illustrative example is shown below:

\smallskip
\noindent\fbox{\parbox{0.95\linewidth}{\small
\textbf{VisionLM:} ``\textit{Dimly lit room; woman in her 30s sits across from older man; expression shifts from worry to cautious hope.}''\\[2pt]
\textbf{AudioLM:} ``\textit{Female, mid-30s; primary: anxiety with underlying hope; voice trembles slightly then steadies; moderate pace, rising pitch at end.}''\\[2pt]
\textbf{Fused prompt:} ``\textit{Anxious woman, early 30s, in a tense conversation. Voice trembles with worry, gradually steadying as cautious hope emerges. Moderate pace, slight rising pitch toward the end.}''
}}
\smallskip

\noindent Full instruction templates for VisionLM, AudioLM, and fusion LLM, along with audio examples, are available at our project demo page.
The fused prompt serves as interpretable ``director note'' that encodes both global affect and temporal emotional progression for the TTS stage. The multimodal LM stack is run offline once per source clip; at synthesis time, the TTS model receives only the final director prompt and target text.

\subsection{Expressive Speech Synthesis}

We use an LLM-based TTS engine that generates discrete speech tokens autoregressively, following recent work on prompt-conditioned and token-based speech synthesis~\cite{guo2023prompttts,lyth2024natural,yang2025emovoice}. The TTS model receives the director prompt and target script, then predicts semantic speech tokens aligned with the requested performance. The architecture in Figure~\ref{fig:arch_diagram} has three components.

\noindent\textbf{(1) Semantic tokenizer.}
We use the CosyVoice tokenizer~\cite{du2024cosyvoice}, a Whisper-based encoder trained for ASR whose intermediate representations are quantized via vector quantization (VQ) at 50\,Hz. The resulting VQ indices are used as semantic speech tokens. These tokens represent linguistic and prosodic content at the sequence level and are later converted to waveform by the vocoder.

\noindent\textbf{(2) Token generator.}
We adopt Qwen2.5-0.5B, a 550M-parameter decoder-only transformer, initialized from pretrained weights and extended with a semantic-token codebook. During training, the model autoregressively predicts grouped audio tokens, using groups of 3. The input is formatted as:

\begin{quote}
\small\texttt{<SYS> Say this sentence following these dubbing instructions: <Direction>. \textbackslash n <Text>}
\end{quote}

\noindent This design makes the director prompt the explicit control interface for expressiveness. The target text specifies what should be spoken, while the direction specifies how it should be performed.

\noindent\textbf{(3) Vocoder and speaker conditioning.}
The vocoder stage, consisting of CosyVoice's flow-matching model and HiFi-GAN~\cite{du2024cosyvoice}, converts semantic tokens into a waveform. \emph{Speaker identity is injected only at this stage}: a neutral-emotion reference utterance from the target speaker conditions the flow-matching model to reproduce the desired timbre. Thus, the token generator predicts speaker-independent semantic tokens, the director prompt controls emotional/prosodic realization, and the vocoder reference controls speaker identity. Using a neutral reference is important because an emotional reference could leak affective cues through the speaker embedding, confounding whether emotion comes from the prompt or from the reference audio.

\subsection{Emotion-Trajectory Metric}
\label{sec:dtw_metric}

Utterance-level emotion similarity is useful for measuring whether synthesized speech has the same overall affect as the reference, but it does not measure whether the emotional arc unfolds in the correct order. We therefore evaluate temporal emotional coherence using Dynamic Time Warping (DTW) over frame-level emotion representations.

Let $\mathbf{e}^{\text{ref}} = (e^{\text{ref}}_1, \dots, e^{\text{ref}}_M)$ and $\mathbf{e}^{\text{syn}} = (e^{\text{syn}}_1, \dots, e^{\text{syn}}_N)$ be Emotion2Vec~\cite{ma2023emotion2vec} frame embeddings extracted at 50\,Hz from the reference and synthesized speech, respectively. DTW finds the minimum-cost warping path $\pi^*$ under cosine distance:
$$
\text{DTW}(\mathbf{e}^{\text{ref}}, \mathbf{e}^{\text{syn}}) =
100 \min_{\pi \in \Pi}
\frac{1}{|\pi|}
\sum_{(i,j) \in \pi}
\left(1 - \cos(e^{\text{ref}}_i, e^{\text{syn}}_j)\right),
$$
\noindent where, $e^t=e_t/||e_t||_2$.
The path-length normalization makes scores comparable across utterances of different durations. Unlike utterance-level cosine similarity (EmoSim), which collapses temporal structure into a single embedding, DTW captures whether emotional changes occur in a similar order while tolerating local speaking-rate differences. This works for expressive resynthesis, where exact frame-level timing is not enforced but overall emotional progression should be preserved. 
Because Emotion2Vec representations may encode information beyond emotion alone, we additionally perform an independent affective validation using separately estimated valence and arousal trajectories.
We compute DTW on sliding-window valence and arousal estimates using a 0.5\,s window and 0.25\,s hop~\cite{wagner2023dawn}.

\section{Experimental Setup}
\label{sec:setup}

\textbf{Datasets.}
We train on EmoVoiceDB~\cite{yang2025emovoice}, MELD~\cite{poria2019meld}, MELD-ST~\cite{chen2024meld}, LibriTTS~\cite{kawamura2024librittspcorpusspeakingstyle}, the English portion of MLS~\cite{Pratap2020MLSAL}, and an internal movie/TV corpus ($\approx$300\,hrs; $\approx$800\,hrs total). For video+audio corpora (MELD, MELD-ST, and the internal corpus), we extract prompts using the full multimodal pipeline. For audio-only corpora, where video is unavailable, we use the AudioLM branch only and train the TTS model with audio-derived director prompts. Evaluation uses the test splits of MELD-ST and EmoVoiceDB and were excluded from every stage of PromptDub training.

MELD-ST contains emotional dialogue clips but does not provide neutral reference utterances for each target speaker. Therefore, using real neutral target-speaker references is structurally impossible in this benchmark. We synthesize neutral target-voice references with YourTTS~\cite{casanova2022yourtts} and use them only for speaker conditioning. Emotion and prosody metrics are still computed against the original emotional ground-truth audio, not against the synthetic neutral reference. This design keeps timbre conditioning fixed while preventing the reference audio from leaking emotional information into the vocoder.

\noindent\textbf{Baselines.}
We compare against EmoVoice~\cite{yang2025emovoice},
trained on EmoVoiceDB and internal emotional speech data ($\approx$40\,hrs), and ParlerTTS~\cite{lyth2024natural},
trained on $\approx$45K\,hrs, using publicly released checkpoints. In the main comparison, each baseline receives its original prompt format. To isolate the effect of PromptDub's generated descriptions from model training and architecture, we also perform a \emph{cross-system prompt transfer} experiment: we replace the original prompts of EmoVoice and ParlerTTS with our fused multimodal director prompts at inference time, without retraining either model. Improvements in this setting directly measure the utility of the generated prompt content independent of the PromptDub backbone.

\noindent\textbf{Evaluation metrics.}
We evaluate emotion modeling, prosody, speaker transfer, intelligibility, and perceptual quality. Global affect is measured by emotion similarity (EmoSim), computed as cosine similarity between utterance-level Emotion2Vec embeddings~\cite{ma2023emotion2vec}. Temporal emotional coherence is measured by the DTW metric described in Section~\ref{sec:dtw_metric}. 
Prosodic consistency is measured using AutoPCP~\cite{seamless}. Speaker similarity is computed with a speaker verification model~\cite{Chen2021WavLM} as cosine similarity to the target neutral reference. Intelligibility is measured by WER using distil-whisper~\cite{gandhi2023distilwhisper}.
Because our goal is expressive resynthesis rather than identity conversion from the original actor, speaker similarity is measured relative to target speaker reference, not the source actor. This isolates the intended target-voice rendering from prosodic alignment.

\noindent\textbf{Training.}
Only the LLM token generator (Qwen2.5-0.5B) is updated; the semantic tokenizer, flow-matching module, and HiFi-GAN vocoder remain frozen. Multimodal description extraction is performed offline. TTS training uses 8$\times$A100 GPUs, batch size 4, AdamW with $\beta=(0.9,0.999)$ and no weight decay, linear warm-up to $10^{-5}$ over 1K steps followed by linear decay. At inference time, we use greedy decoding with repetition penalty of $1.2$. No baseline model is retrained unless explicitly stated.


\begin{table*}[t]
\setlength\tabcolsep{2pt}
\centering
\caption{Objective evaluation results. Arrows (↑/↓) indicate whether higher/lower is better. 
*Ground-truth WER reflects ASR error on noisy in-the-wild recordings and is reported only as reference point; WER comparisons are primarily among TTS systems.}
\vspace{-5px}
\resizebox{0.85\linewidth}{!}{
\begin{tabular}{lcccccccccc}
\toprule
\multirow{2}{*}{\textbf{Model}} & \multicolumn{2}{c}{\textbf{Emotion} (↑/↓)} & \multicolumn{2}{c}{\textbf{Valence Error}} & \multicolumn{2}{c}{\textbf{Arousal Error}} & \multirow{2}{*}{\textbf{AutoPCP} (↑)} & \multirow{2}{*}{\textbf{Speaker Sim.} (↑)} & \multirow{2}{*}{\textbf{WER (↓)}} \\
\cmidrule(lr){2-3} \cmidrule(lr){4-5} \cmidrule(lr){6-7}
& \textbf{EmoSim} (↑) & \textbf{DTW} (↓) & \textbf{MAE} (↓) & \textbf{DTW} (↓) & \textbf{MAE} (↓) & \textbf{DTW} (↓) & & & \\
\midrule
EmoVoice\cite{yang2025emovoice} & 0.87 & 34.07 & 0.25 & 1.81 & \textbf{0.13} & 2.64 & $2.31 \pm 0.50$ & $0.32 \pm 0.11$ & 13.88\% \\
ParlerTTS\cite{lyth2024natural} & 0.87 & 30.12 & 0.21 & 1.65 & 0.23 & 2.32 & $2.42 \pm 0.50$ & $0.05 \pm 0.10$ & 17.64\% \\
PromptDub (Ours) & \textbf{0.90} & \textbf{15.75} & \textbf{0.18} & \textbf{1.32} & \underline{0.14} & \textbf{1.39} & \textbf{2.69 $\pm$ 0.56} & \textbf{0.32 $\pm$ 0.11} & \textbf{12.53\%} \\
\midrule
Ground Truth (Eval) & \multicolumn{7}{c}{} & \multicolumn{1}{c}{} & 29.88\%* \\
\bottomrule
\end{tabular}
}
\label{tab:objective}
\vspace{-10px}
\end{table*}

\begin{table*}[t]
\setlength\tabcolsep{2pt}
\centering
\caption{Ablation studies for baseline and proposed models.}
\vspace{-5px}
\resizebox{0.7\linewidth}{!}{
\begin{tabular}{llccccccc}
\toprule
\multirow{2}{*}{\textbf{Model}} & \multirow{2}{*}{\textbf{Modality}} & \multirow{2}{*}{\textbf{TTS Prompt}} 
& \multicolumn{2}{c}{\textbf{Emotion}} & \multicolumn{2}{c}{\textbf{Valence Error}} & \multicolumn{2}{c}{\textbf{Arousal Error}} \\
\cmidrule(lr){4-5} \cmidrule(lr){6-7} \cmidrule(lr){8-9}
& & & \textbf{EmoSim (↑)} & \textbf{DTW (↓)} & \textbf{MAE (↓)} & \textbf{DTW (↓)} & \textbf{MAE (↓)} & \textbf{DTW (↓)} \\
\midrule
\multirow{2}{*}{EmoVoice} 
& Audio & Original 
& 0.87 & 34.07 & 0.25 & 1.81 & 0.13 & 2.64 \\
& Audio + Video & Ours 
& 0.89 & 20.12 & 0.24 & 1.58 & 0.15 & 1.75 \\
\midrule
\multirow{2}{*}{ParlerTTS} 
& Audio & Original 
& 0.87 & 30.12 & 0.21 & 1.65 & 0.23 & 2.32 \\
& Audio + Video & Ours 
& 0.87  & 21.49  & 0.23 & 1.48 & 0.20 & 2.13 \\
\midrule
\multirow{4}{*}{PromptDub} 
& Audio & w/o emotions
& 0.87 & 19.33 & 0.21 & 1.34 & 0.19 & 1.67 \\
& Audio & w/o vocal traits
& 0.88 & 21.23 & 0.24 & 1.57 & 0.13 & 1.52 \\
& Audio & w/o video
& 0.88 & 18.09 & 0.20 & 1.32 & 0.18 & 1.58 \\
& Audio + Video & Ours  
& 0.90 & 15.75 & 0.18 & 1.32 & 0.14 & 1.39 \\
\bottomrule
\end{tabular}
}
\label{tab:ablations}
\vspace{-15px}
\end{table*}

\section{Results}
\label{sec:results}


We evaluate PromptDub along three questions. First, how does the complete PromptDub system compare with existing expressive TTS systems in preserving global affect and temporal emotional trajectory? Second, do these gains come without degrading intelligibility, speaker similarity, or prosodic consistency? Third, are improvements attributable to the proposed director prompts rather than only to differences in the PromptDub TTS backbone or training data? Table~\ref{tab:objective} provides a whole-system comparison, whereas the cross-system prompt-transfer experiment in Table~\ref{tab:ablations} serves as the primary controlled evaluation of the proposed prompt representation. Table~\ref{tab:subjective} reports human evaluation.

\subsection{Emotion Modeling}

\textbf{Global affect.}
PromptDub achieves the highest utterance-level emotion similarity, with EmoSim increasing from 0.87 for both baselines to 0.90 for our system (Table~\ref{tab:objective}). This indicates that the generated speech better matches the overall affective state of the reference performance.

\noindent\textbf{Temporal emotional alignment.}
The larger gains appear in trajectory-level emotion modeling. PromptDub obtains the lowest emotion DTW distance (15.75), improving over ParlerTTS by 48\% and EmoVoice by 54\%. 
These whole-system results show that PromptDub produces substantially closer emotion trajectories than the evaluated baselines. The same pattern holds for valence and arousal trajectories. PromptDub achieves the best valence DTW (1.32) and arousal DTW (1.39), while also obtaining the lowest valence MAE (0.18) and competitive arousal MAE (0.14). Although EmoVoice has a slightly lower arousal MAE (0.13), its arousal DTW is substantially worse (2.64 vs.\ 1.39), suggesting that it may match the average arousal level but not the temporal evolution of arousal across the utterance. Because the systems differ in training data and architecture, however, Table~\ref{tab:objective} alone does not isolate the contribution of the director prompts; we examine this directly through cross-system prompt transfer in Section~\ref{sec:ablation}.

\noindent\textbf{Why does temporal alignment improve without explicit timing?}
PromptDub does not receive frame-level emotion labels or forced timing constraints. Instead, the fused descriptions encode \emph{relative} temporal structure through language, such as ``builds from anxiety to cautious hope'' or ``voice trembles then steadies.'' These cues specify the order of emotional and vocal changes, which the token generator can realize through prosodic variation across the output sequence. Since DTW tolerates local rate differences while measuring whether the trajectory follows a similar shape and order, these language-level temporal cues are sufficient to produce large trajectory-alignment gains.

\subsection{Utility Evaluation}
\label{sec:utility_eval}

We next verify that improved expressiveness does not come at expense of basic synthesis utility. As shown in Table~\ref{tab:objective}, PromptDub obtains the best WER among the synthesized systems (12.53\%), compared with 13.88\% for EmoVoice and 17.64\% for ParlerTTS. This suggests that the richer expressive prompts do not harm intelligibility.
The ground-truth recordings have higher ASR WER (29.88\%), which should not be interpreted as lower human intelligibility.\footnote{These source clips come from noisy, in-the-wild dialogue with background sound, reverberation, overlapping speech, and acted delivery, whereas synthesized outputs are cleaner and generated directly from the target transcript. We therefore use WER primarily to compare recognizability among synthesized systems, not as an absolute claim that synthetic speech is more intelligible than the original recordings.} 
PromptDub also matches EmoVoice in speaker similarity (0.32) and substantially exceeds ParlerTTS (0.05). PromptDub further achieves the highest AutoPCP score (2.69 vs.\ 2.31 for EmoVoice and 2.42 for ParlerTTS), indicating stronger prosodic consistency with the target rendering. 

\subsection{Ablation Studies}
\label{sec:ablation}

We use Table~\ref{tab:ablations} to answer two questions: whether the generated director prompts transfer to other TTS systems, and which prompt components matter most within PromptDub.

\noindent\textbf{Cross-system prompt transfer.}
To separate prompt quality from model architecture and training data, we replace the original prompts of EmoVoice and ParlerTTS with PromptDub's fused multimodal descriptions at inference time, without retraining either model. This experiment is a direct test of whether the director prompts themselves carry useful expressive information.

The results show large trajectory-level improvements. For EmoVoice, emotion DTW decreases from 34.07 to 20.12, a 41\% reduction. For ParlerTTS, emotion DTW decreases from 30.12 to 21.49, a 29\% reduction. Global EmoSim changes only modestly, which suggests that the primary benefit of PromptDub descriptions is not simply changing the coarse emotion category, but improving the temporal organization of the performance. Valence and arousal trajectory metrics show the same trend: for example, EmoVoice's valence DTW improves from 1.81 to 1.58 and arousal DTW improves from 2.64 to 1.75.

These results are important because the external systems are not retrained. The gains therefore cannot be attributed solely to PromptDub's TTS backbone; they indicate that multimodal director prompts are a useful intermediate representation for prompt-conditioned expressive synthesis.

\noindent\textbf{PromptDub component removal.}
We next remove individual information sources from PromptDub's own director prompts. Removing visual context while retaining the AudioLM-derived attributes increases emotion DTW from 15.75 to 18.09, a 14.9\% degradation. This shows that visual information contributes beyond the source audio alone, likely by clarifying scene context, character intent, and nonverbal affect.

Removing explicit emotion attributes worsens emotion DTW to 19.33, a 22.7\% degradation, while removing vocal traits produces the largest degradation, increasing DTW to 21.23, or 34.8\%. This suggests that vocal delivery cues such as pitch movement, speaking rate, tremor, and intensity are especially important for matching the source performance's temporal contour. Across these ablations, global EmoSim remains relatively close, but trajectory DTW changes substantially, reinforcing that the main effect of PromptDub is improved temporal expressiveness rather than only global emotion matching.

\subsection{Listening Test}
\label{sec:listening_test}

\begin{table}[t]
\setlength\tabcolsep{2pt}
  \caption{Human listening test. Speech Naturalness MOS is reported with 95\% confidence intervals. ABX preference measures which synthesized sample better matches the reference in emotion and prosody.}
  \vspace{-5px}
  \label{tab:subjective}
  \centering
  \resizebox{\linewidth}{!}{
      \begin{tabular}{lccc}
        \toprule
        \textbf{Test} & \textbf{Ground truth} & \textbf{EmoVoice} & \textbf{PromptDub (Ours)} \\
        \midrule
        Naturalness MOS & 3.97 $\pm$ 1.12 & 4.64 $\pm$ 0.56 & 4.59 $\pm$ 0.59  \\
        ABX preference & -- & 9\% & \textbf{91\%} \\
        \bottomrule
      \end{tabular}
    }
    \vspace{-15px}
\end{table}

To corroborate the objective results with human perception, we conduct two subjective evaluations: a Speech Naturalness MOS test and an ABX preference test for emotional and prosodic alignment. The results are summarized in Table~\ref{tab:subjective}.

\noindent\textbf{Speech Naturalness MOS.}
Listeners (N=45) rated each 20 samples on a five-point scale for overall speech naturalness. PromptDub achieves a MOS of $4.59 \pm 0.59$, statistically indistinguishable from EmoVoice ($4.64 \pm 0.56$, $p=0.073$). The ground-truth recordings receive a lower score ($3.97 \pm 1.12$), likely due to background and environmental noise in MELD-style dialogue recordings. These results indicate that PromptDub's improvements in emotion modeling and temporal alignment do not come at the cost of perceived synthesis quality.

\noindent\textbf{ABX preference.}\footnote{We compare against EmoVoice rather than ParlerTTS because PromptDub and EmoVoice have matched speaker similarity in Table~\ref{tab:objective}; including ParlerTTS would confound expressive alignment with target-speaker mismatch.}
The ABX test directly evaluates expressive alignment. For each trial, listeners (N=20) were presented with the reference utterance and two synthesized versions of the same line: one from EmoVoice and one from PromptDub. They were asked to choose which synthesized sample was closer to the reference in emotion and prosody, including speaking rate, pauses, and emphasis. Each participant rated 30 such ABX trials. Overall, PromptDub was preferred in 91\% of judgments, compared with 9\% for EmoVoice. This strong preference confirms that listeners perceive the multimodal director prompts as producing speech that is more faithful to the emotional intent and delivery of the source performance.

\section{Discussion}
\label{sec:discussion}

Our results support the central premise of PromptDub that expressive dubbing benefits from converting multimodal evidence into an explicit, human-readable control signal. By fusing visual context, source-side vocal delivery, and script information into concise director prompts, PromptDub improves both global affect and temporal emotional alignment while maintaining competitive intelligibility, speaker similarity, and perceived naturalness. The strongest gains appear in trajectory-level metrics, suggesting that the main benefit is not simply selecting the right emotion category, but guiding how emotion and delivery evolve across the utterance.

The ablations further show that these gains come from complementary sources of information. Visual cues help recover scene context and character intent, while audio-derived emotion and vocal traits capture how the source actor realizes that intent through pitch, rate, intensity, and stability. 
Importantly, cross-system prompt transfer improves EmoVoice and ParlerTTS without retraining, supporting director prompts as an interpretable, editable, and transferable control interface. 

PromptDub is deliberately scoped to \emph{expressive dubbing resynthesis}, not full end-to-end dubbing. We isolate performance transfer from translation, duration control, and lip synchronization, which remain important directions for future work. Several limitations also remain. The data is relatively short-form; the frozen prompt-generation stack can hallucinate or misread subtle audiovisual cues; temporal control is expressed coarsely in language rather than at word- or frame-level resolution; and the LLM-TTS pipeline is computationally heavy. Future work will target multilingual and translation-aware synthesis, dialog-level prompting, explicit segment-level prosody control, stronger robustness checks, and more efficient deployment.

\section*{Acknowledgments}
This work was conducted as part of an internship at Amazon. We are grateful to Abhinav Jain, Abhishek Yanamandra, Tuan Dinh, Zhu Liu, and Vimal Bhat for helpful discussions, feedback on experimental design, and guidance that substantially shaped this paper. We also thank the Amazon internship program for its support and the resources provided during this project.

We used LLMs to assist with writing tasks including grammar, style, and clarity. We did not rely on any automated tools for experimental design, data analysis, or result interpretation.

\bibliographystyle{IEEEtran}
\bibliography{mybib}

\end{document}